\documentclass[sigconf]{acmart}
\usepackage{xspace}
\usepackage{pifont}
\usepackage{enumitem}

\usepackage{booktabs}
\usepackage{array}

\newcommand{\ie}{i.e.,\xspace}

\newcommand{\eg}{e.g.,\xspace}

\usepackage{xcolor}

\definecolor{workflowPalette}{HTML}{EFC9C5}
\definecolor{workflowData}{HTML}{D7E3FA}
\definecolor{workflowDesign}{HTML}{DDEFD8}
\definecolor{workflowMaterial}{HTML}{FFF1C7}
\newcommand{\workflowchip}[1]{\begingroup\setlength{\fboxsep}{0pt}\setlength{\fboxrule}{0.2pt}\raisebox{0.08ex}{\fcolorbox{black}{#1}{\rule{0pt}{0.9em}\rule{0.9em}{0pt}}}\endgroup\hspace{0.45em}}

\newcommand{\galleryurl}{{\small \url{https://osf.io/m2xjf/overview?view_only=1ff0fe1a3daf452ea3e2cd68200f21e5 }}}
\newcommand{\evaluationurl}{{\small \url{https://osf.io/m2xjf/overview?view_only=1ff0fe1a3daf452ea3e2cd68200f21e5 }}}

\newcommand{\toolurl}{{\small \url{https://centralelyon.github.io/descript-sketches}} }
\newcommand{\codeurl}{{\small \url{https://github.com/centralelyon/descript-sketches} }}

\newcommand{\nbParticipants}{$5$}

\newcommand{\tool}{\textsc{Descript}}

\AtBeginDocument{%
  }

\setcopyright{none}               
\renewcommand\footnotetextcopyrightpermission[1]{} 
\begin{document}

\title{\tool: Creating and Composing Reusable Image-Based Palettes from Hand-Crafted Material}

\author{Théo Jaunet}
\correspondingauthor
\affiliation{%
  \institution{Centrale Lyon, LIRIS UMR 5205}
  \city{Écully}
  \country{France}}
\email{theo.jaunet@ec-lyon.fr}

\author{Romain Vuillemot}
\affiliation{%
  \institution{Centrale Lyon, LIRIS UMR 5205}
  \city{Écully}
  \country{France}}
\email{romain.vuillemot@ec-lyon.fr}

\renewcommand{\shortauthors}{Jaunet et al.}


\begin{abstract}
\tool\ is an authoring environment for building reusable palettes of image-based marks and composing them into anchored glyphs that represent multidimensional data. Authors extract and refine these marks from hand-crafted material, such as sketches, paintings, and illustrations, and reuse them as editable, data-bound components, entering and revisiting this workflow through four authoring paths: material-, palette-, data-, or design-first. We report a formative study with five designers combining a guided task and an open-ended activity, alongside a gallery of their creations. Participants appropriated these authoring paths to support their design strategies, adapting visual vocabularies to express personal interpretations of their data, while encountering challenges in material preparation, composition, and scaling to larger datasets. We discuss implications for supporting flexible authoring, reuse across tools and projects, and the provenance of reused visual material.
\end{abstract}


\begin{teaserfigure}
\centering
 \includegraphics[width=\textwidth]{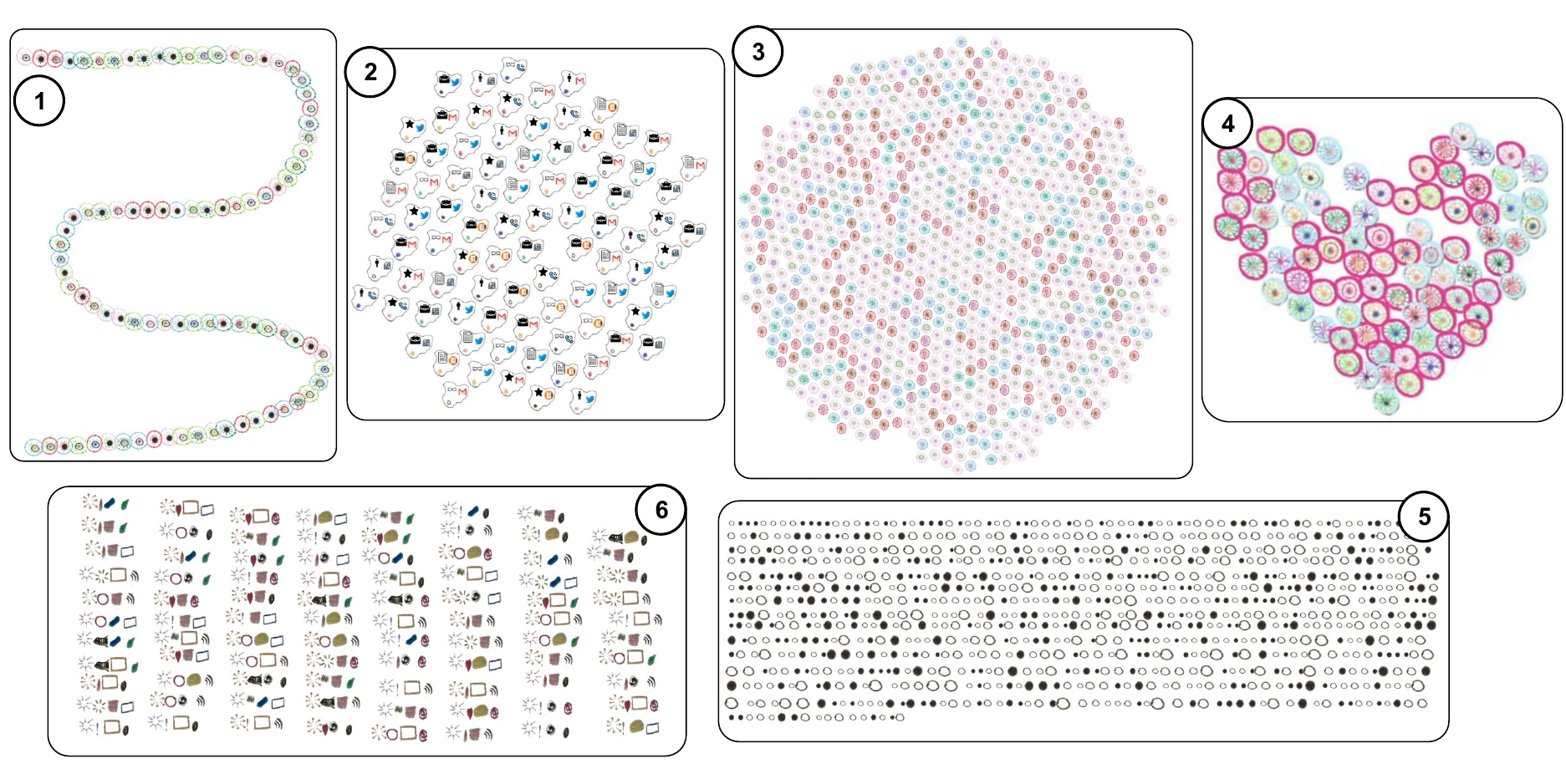}
  \caption{Gallery of visualizations created by study participants with \tool, illustrating how reusable palettes of image-based marks from hand-crafted material can be composed and adapted to express personal interpretations of data. Designs \ding{172}, \ding{173}, \ding{175}, and \ding{177} represent Dear Data's Week 15, \textit{``A Week of Compliments''}, while \ding{174} and \ding{176} represent the Titanic dataset.}
    \Description[Six visualizations showing reusable image-based palettes]{Six numbered examples show different compositions and layouts of image-based marks. Example 1 arranges circular glyphs along a path. Example 2 groups small pictorial symbols within irregular outlines. Example 3 is a rounded arrangement of colored circular glyphs. Example 4 arranges related circular marks into a heart shape. Example 5 displays rows of black outlined and filled circles of varying sizes. Example 6 places short sequences of hand-drawn symbols in a grid.}
  \label{fig:teaser}
\end{teaserfigure}

\maketitle

\pagestyle{plain}

\section{Introduction}

Hand-crafted visual material includes sketches, paintings, and illustrations created with physical or digital tools and materials (\eg pen and paper, paint, and graphical editors). Its expressive shapes, textures, and irregularities offer a rich visual vocabulary for personal data communication. Projects such as \emph{Dear Data}~\cite{lupi_dear_2016}, \emph{Dear Data Two}~\cite{shaffer_dear_2016}, and work associated with the Data Humanism movement~\cite{lupi_data_2017} illustrate how authors use this vocabulary to represent everyday experiences. Because their marks are crafted individually rather than generated from a fixed set of geometric primitives, these visualizations can achieve a distinctive and personal character that is difficult to reproduce with standard charts. Yet such material is usually treated as a finished graphic, not as a reusable component of visualization authoring.

Reusing hand-crafted material captured as images is challenging in data-driven visualization authoring environments: the image preserves the appearance of the marks (\eg their texture), but not their individual semantics, data mappings, or compositional relationships. Consider a visualization in which each observation combines a square for a topic, a circle for a person, and a small symbol for a communication medium. Adapting this design means reorganizing the alternatives for each attribute while keeping their spatial relationships consistent as marks or data change. This is a nontrivial task, since marks sampled from hand-crafted material vary in size, shape, and alignment, so an arrangement that works for one combination may not fit another.

 Illustration tools such as Adobe Illustrator~\cite{adobe_inc_adobe_2025} and analog tools such as pen and paper preserve expressive control, but maintaining data mappings and revising designs require repeated manual effort~\cite{liu_data_2018, bigelow_reflections_2014}. On the other hand, conventional data-driven visualization tools provide systematic mechanisms for binding data to visual properties. Systems such as ggplot2~\cite{valero-mora_ggplot2_2010} and Vega-Lite~\cite{satyanarayan_vega-lite_2016}, as well as lower-level libraries such as D3~\cite{bostock_d3_2011}, are primarily organized around structured visual properties and geometric primitives. This creates a gap between the expressive qualities of hand-crafted material and the reusable, geometry-oriented structure expected by data-driven authoring tools.

The visualization community has sought to address this gap through novel authoring primitives, encodings, and workflows such as sketch-based systems~\cite{xia_dataink_2018} and reusable templates~\cite{qi_sketch2data_2025}. These approaches help authors create expressive marks or reuse predefined structures. Image-based systems such as DataQuilt~\cite{zhang_dataquilt_2020} go further, showing how regions of raster images can be incorporated into visualizations through direct manipulation. However, such approaches do not support the full end-to-end process, from extracting marks from hand-crafted visual material to organizing marks into reusable collections or multidimensional graphical elements such as glyphs. Furthermore, such systems do not provide the flexibility required for creative authoring tasks involving multiple authoring paths (\ie drawing missing elements or repurposing existing marks). 

In this paper, we introduce \tool, an authoring environment centered on \emph{reusable raster palettes and their composition}. Authors extract regions from source images as \emph{image-based marks} and curate related marks into \emph{palettes}, each of which can be associated with a data attribute. A \emph{glyph} combines marks from several palettes through anchor points to represent multiple attributes of a data item. Palettes organize the alternatives for each part of the glyph, while anchors specify how those parts fit together. This structure lets authors revise individual marks, their mappings, and their placement, then inspect the resulting glyphs across data items. The current prototype focuses on \textit{unit visualizations}~\cite{park_atom_2018}, with one glyph per data item arranged in grids, scatterplots, or force-directed layouts; we discuss extensions to other visualization types and a broader range of source material at the end of the paper.

\begin{figure}
    \centering
    \includegraphics[width=.8\linewidth]{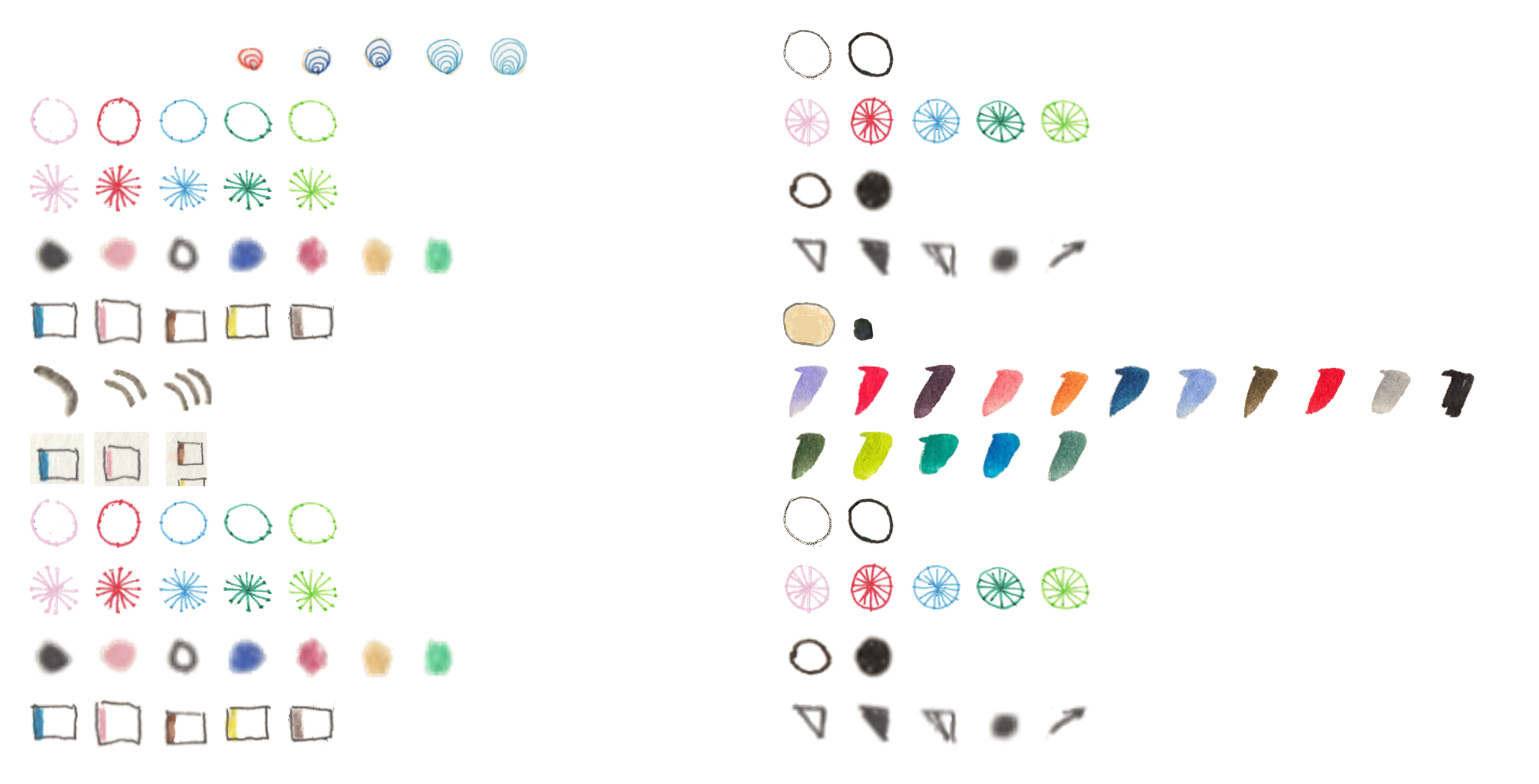}
    \caption{Example of palettes extracted from hand-crafted visual material using \tool.}
    \Description[Palettes of hand-crafted marks]{Two columns of palettes as groups of image-based marks, including colored circular strokes, filled dots, squares with colored edges, curved lines, triangles, and arrows.}
    \label{fig:crafted-materials}
\end{figure}

We demonstrate \tool's expressiveness through a gallery of examples created by designers, ranging from glyph-oriented and data-oriented designs to more refined, generative, and hybrid compositions (representative results are shown in Figure~\ref{fig:teaser}). We further report feedback from a formative evaluation with two complementary activities: a guided task examining whether designers can complete the end-to-end workflow and an open-ended activity examining how the authoring paths support expressive visualization design. We distill our contributions as follows:

\begin{itemize}

    \item \textbf{A flexible workflow and several authoring paths} for transforming regions of hand-crafted visual material into reusable and composable palettes of image-based marks.
    \item \textbf{\tool, an authoring environment} that implements this workflow and the different authoring paths.
    \item \textbf{A gallery of designer-created examples and a formative study with designers}, which together demonstrate \tool's expressiveness and illustrate how participants appropriated its workflow to pursue their own authoring strategies.

\end{itemize}

\tool\ is available online as an interactive prototype at \toolurl. Its source code and data are available as an open-source project at \codeurl, including a standalone demonstration of its use with D3~\cite{bostock_d3_2011}.

\section{Related Work}

We review the work related to the visualization design space of graphical marks, in particular, marks based on images or strokes, and their use in current visualization authoring tools and toolkits.

\subsection{Hand-Crafted and Personal Visualizations}

We use the term \textbf{hand-crafted visual material} to refer to sketches, paintings, and illustrations produced by hand or through graphical editing, using physical or digital tools such as pen and paper, paint, or graphical editors. Their distinctive shapes, textures, and irregularities provide a visual vocabulary for personal storytelling. Projects such as \emph{Dear Data}~\cite{lupi_dear_2016} and \emph{Dear Data Two}~\cite{shaffer_dear_2016} illustrate how authors use this vocabulary to communicate everyday experiences, supporting forms of data expression centered on individuality, reflection, and engagement~\cite{pousman_casual_2007}.

Beyond their artistic appeal, such expressive visual styles can shape how people experience visualizations. Embellishments and graphical decorations can improve memorability without hindering comprehension~\cite{bateman_useful_2010,borkin_beyond_2016}, pictorial representations can increase engagement~\cite{haroz_isotype_2015}, and infographic aesthetics more broadly influence perception, attractiveness, and interpretation~\cite{borgo_empirical_2012,harrison_infographic_2015}.

Rendering techniques provide ways to bring these visual qualities into data-driven visualizations. Artifact-Based Rendering, for instance, draws its visual language from colors, lines, textures, and forms found in traditional physical media or in nature~\cite{johnson_artifact-based_2019}. Other techniques give precise vector graphics a sketchy, hand-drawn appearance, while retaining a vocabulary of conventional graphical primitives~\cite{wood_sketchy_2012}. Together, these approaches show how the qualities of physical material can inform the rendering of data.

Authoring systems have also targeted personal expression directly. DataSelfies~\cite{kim_dataselfie_2019}, TimeSplines~\cite{offenwanger_timesplines_2024}, and Data Garden~\cite{offenwanger_datagarden_2025} enable authors to represent personal data through hand-crafted marks and domain-specific layouts. These works motivate the need to preserve the individual variations and imperfections of authored material. Our approach builds on this motivation by organizing elements of hand-crafted material into reusable structures for data binding and composition.

\subsection{Images for Data Visualization Authoring}

Raster images have been explored in visualization for purposes ranging from artistic representation to pictorial graphical marks~\cite{viegas_artistic_2007,felton_photoviz_2016}. Other approaches use photographs as contextual backgrounds: Infomages~\cite{coelho_infomages_2020} embeds charts into a source image, while Graphoto~\cite{park_graphoto_2018} deforms a photograph to follow the shape of a line chart. SceneLoom~\cite{gao_sceneloom_2026} uses vision-language models to align data visualizations with real-world scene images through visual and semantic relationships, for data storytelling purposes. In these cases, the image provides context or becomes the visual substrate of one chart rather than a collection of reusable marks.

Images also serve as repeated symbols in Isotype visualizations~\cite{neurath_international_1936,haroz_isotype_2015} and pictographs~\cite{burns_designing_2022}. Their identity generally remains fixed, with data encoded through repetition and arrangement rather than transformations of the images themselves. InfoNice~\cite{wang_infonice_2018} supports infographic authoring with a reusable icon library. Vistylist~\cite{shi_supporting_2022} applies style transfer to pictorial charts, while ChartSpark~\cite{xiao_let_2024} generates pictorial material with text-to-image models.

Closer to our approach, DataQuilt~\cite{zhang_dataquilt_2020} connects the extraction of image regions, colors, and textures with data binding and iterative refinement through direct manipulation. We refer to sampled regions used as data-bound graphical elements as \textbf{image-based marks}. Like the geometric primitives used in visualization toolkits based on the Grammar of Graphics~\cite{wilkinson_grammar_2011}, these marks can be instantiated for multiple data items, while their position, size, orientation, and opacity can encode data attributes. PiCCL~\cite{shi_piccl_2025} provides a language for constructing pictorial charts from marks, glyphs, and collections, with operators for data encoding and composition. It supports nested structures, part-aware transformations, and reuse of pictorial components. These works establish support for data-bound image elements and reusable pictorial compositions. Our focus is the interactive curation of palettes of alternative raster marks and their coordination within a shared glyph design, where authors can revise images, data associations, and anchors while inspecting different combinations.

\subsection{Reusable and Generative Visual Structures}

Reusable graphical structures allow an authored design to be applied beyond its original dataset or rendering. Sketch2Data~\cite{qi_sketch2data_2025} reverse-engineers hand-drawn visualizations into reusable vector templates, separating a representative design into constituent marks and data mappings. DataWink~\cite{xie_datawink_2026} similarly extracts data encodings from existing SVG visualizations using AI, allowing their geometric primitives and mappings to be reused. Both approaches recover editable structure from an existing visualization.

Reusable structures can also be authored directly. StructGraphics~\cite{tsandilas_structgraphics_2021} enables authors to construct graphical structures before choosing a dataset, combining shared visual properties and persistent layout constraints with deferred data binding. Manipulable Semantic Components (MSC)~\cite{liu_manipulable_2025} provides an object model of visualization scenes and operations for generating and modifying their components, supporting authoring, deconstruction and reuse, as well as animation specifications. These approaches demonstrate the value of explicitly representing graphical structure and its relationship to data. Our work focuses on curating heterogeneous raster marks as reusable alternatives within such structures.

Reusable structures also support the design of \textbf{glyphs}, which combine multiple visual encodings to represent multidimensional data~\cite{chernoff_use_1973,borgo_glyph-based_2013,brehmer_generative_2022}. Diatoms~\cite{brehmer_generative_2022} generates and compares glyph designs by sampling from palettes of mark shapes, encoding channels, and scaffold shapes. Its focus is generating alternative combinations of these design resources. We examine how authors curate the raster alternatives themselves and adjust their relationships within a shared glyph composition. Building on the use of palettes for organizing graphical material~\cite{brehmer_generative_2022,zhang_dataquilt_2020}, we use the term \textbf{palettes} for curated collections of image-based marks (Fig.~\ref{fig:crafted-materials}) that share a semantic role, visual style, or set of alternatives. Like a color palette, a mark palette provides a reusable visual vocabulary: authors can select, edit, and bind coherent image-based marks without repeatedly sampling or redrawing them.

\begin{figure}
    \centering
    \includegraphics[width=.7\linewidth]{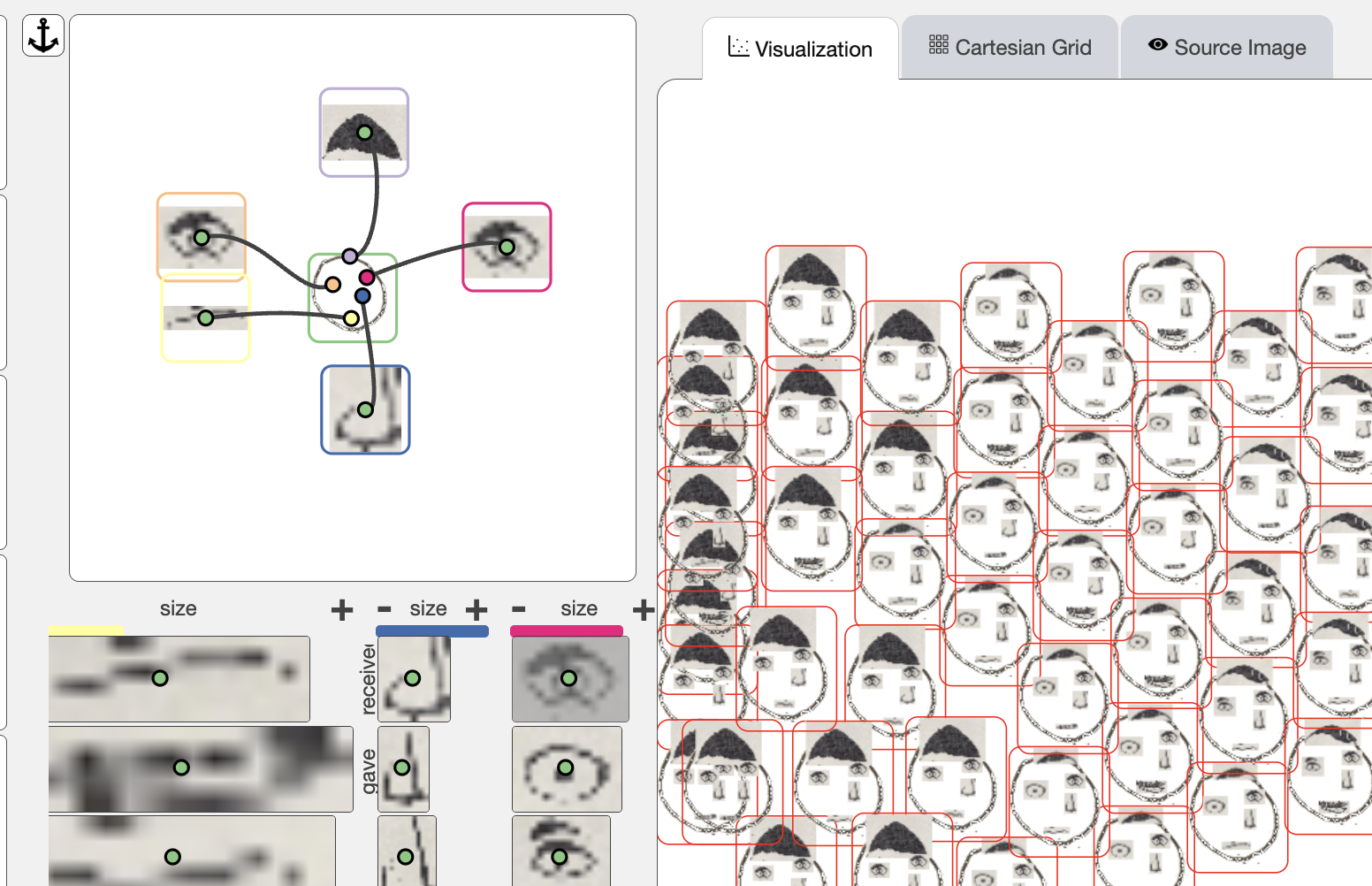}
    \caption{Glyph composition to create multidimensional visualizations in a similar way to Chernoff Faces~\cite{chernoff_use_1973}. A central palette contains \emph{anchors} to associate other palettes in a hierarchical way~\cite{ward_taxonomy_2002} using anchor points represented as connected, colored circles.}
    \Description[Glyphs through anchors of a facial representation]{The visualization preview displays many faces assembled from various alternatives as palettes of extracted marks. A glyph is then created with a hierarchical structure with various glyphs composition as result.}
    \label{fig:glyph-composition}
\end{figure}

In our representation, a glyph composes image-based marks drawn from multiple palettes through anchor points in a hierarchical way~\cite{ward_taxonomy_2002}. Marks remain independently editable, while anchor relationships provide shared placement rules that authors can refine for individual samples. Such compositions occur throughout the \emph{Dear Data} corpus~\cite{lupi_dear_2016}; Fig.~\ref{fig:glyph-composition} shows another example inspired by Chernoff faces~\cite{chernoff_use_1973}. Our work connects the curation of raster palettes with glyph composition while preserving each sampled mark as an editable component, in order to reproduce complex graphical elements and provide flexibility during the authoring process.

\subsection{Authoring and Creative Workflows}

Visualization authoring is often modeled as a linear, data-first pipeline that begins with a dataset and ends with a rendered visualization~\cite{card_readings_1999}. Authors bind data items and attributes to marks and visual channels, then adjust layout and presentation. Direct-manipulation systems make these operations available through interactive interfaces: Lyra~\cite{satyanarayan_lyra_2014}, Charticulator~\cite{ren_charticulator_2019}, and Data Illustrator~\cite{liu_data_2018} enable authors to construct customized visualizations while preserving data bindings. Similarly, iVoLVER~\cite{mendez_ivolver_2016} supports the interactive construction of visual representations, while ChartAccent~\cite{ren_chartaccent_2017} extends authoring to expressive annotations and narrative embellishments.

Sketch-based systems bring the creation of graphical marks into this process. SketchStory~\cite{bongshin_lee_sketchstory_2013} introduced sketch-based data storytelling, while DataInk~\cite{xia_dataink_2018} lets authors begin with freehand marks, compose them into glyphs, and bind them to data. DataToon~\cite{kim_datatoon_2019} supports animation with similarly drawn marks, and Data-Driven Guides~\cite{kim_data-driven_2017} combines drawing with data-aware constraints. These systems preserve the immediacy of drawing while connecting authored marks to data-driven representations.

Other approaches provide starting resources that authors can adapt or explore. Sketch2Data begins with a representative sketch from which it derives a reusable template~\cite{qi_sketch2data_2025}, while Diatoms begins with data and palettes from which it generates design alternatives~\cite{brehmer_generative_2022}. Input visualizations further invert the conventional pipeline by using a visual representation to collect or modify data~\cite{bressa_input_2024}. Together, these works show how authoring can begin from data, marks, templates, or an existing representation, with different requirements for drawing skill, interaction effort, and formal specification~\cite{satyanarayan_critical_2020}.

In creative practice, these starting resources and design intentions may evolve through iterative exploration~\cite{bigelow_reflections_2014,parsons_beyond_2026}. We use the term \textbf{authoring path} to describe the sequence of operations an author follows from a starting point, including revisiting earlier decisions during refinement. For example, an author may begin by composing existing marks, then return to source material to extract a missing element before continuing with data binding. Our focus is on connecting such paths around reusable image-based palettes and glyph compositions. Keeping these structures editable allows authors to move among source material, palettes, data, and designs while retaining the marks, mappings, and spatial relationships already established.

\begin{figure}[t!]
    \centering
    \includegraphics[width=.9\linewidth]{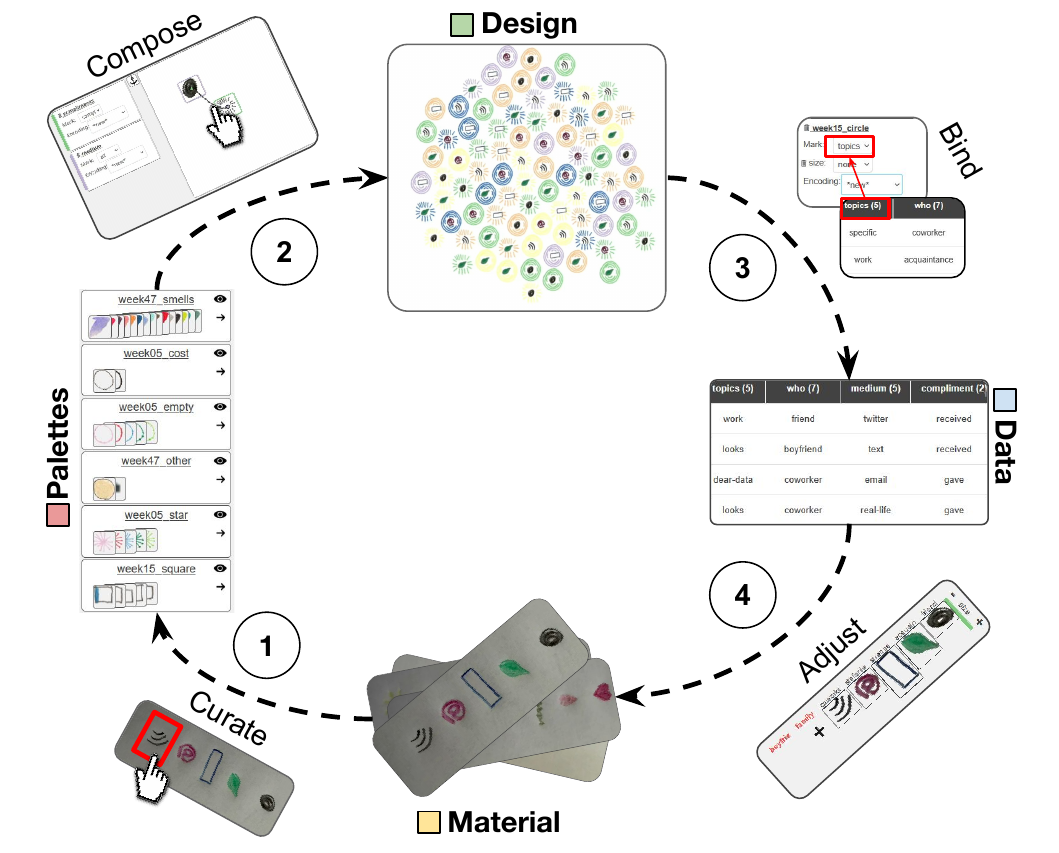}
    \caption{An authoring path from the \textbf{\em Material-first} entry point,~\ding{172} continuing with extraction from a \textbf{source image} and \textbf{mark processing} (to clean extracted marks and create design variations), to form a \textbf{palette collection}. Then~\ding{173} these palettes are then associated to compose a glyph, and ~\ding{174} bounded to data, which~\ding{175} helps to adjust material (\eg complete missing marks).}
    \Description[Iterative extraction and refinement of marks from source material, to visualization and data.]{Four stages to create reusable palettes: extracting marks, organizing a palette collection, and glyph composition, data binding, and adjustments.}
    \label{fig:edit}
\end{figure}

\section{The \tool\ Authoring Environment}

 We present \tool, an authoring environment for creating reusable palettes of image-based marks and composing them into editable, data-bound glyphs. We first present its underlying design goals, and then describe key concepts, workflows and authoring paths it implements.

\subsection{Design Goals}

\begin{figure*}
    \centering
    \vspace{-1cm}
    \includegraphics[width=0.8\linewidth]{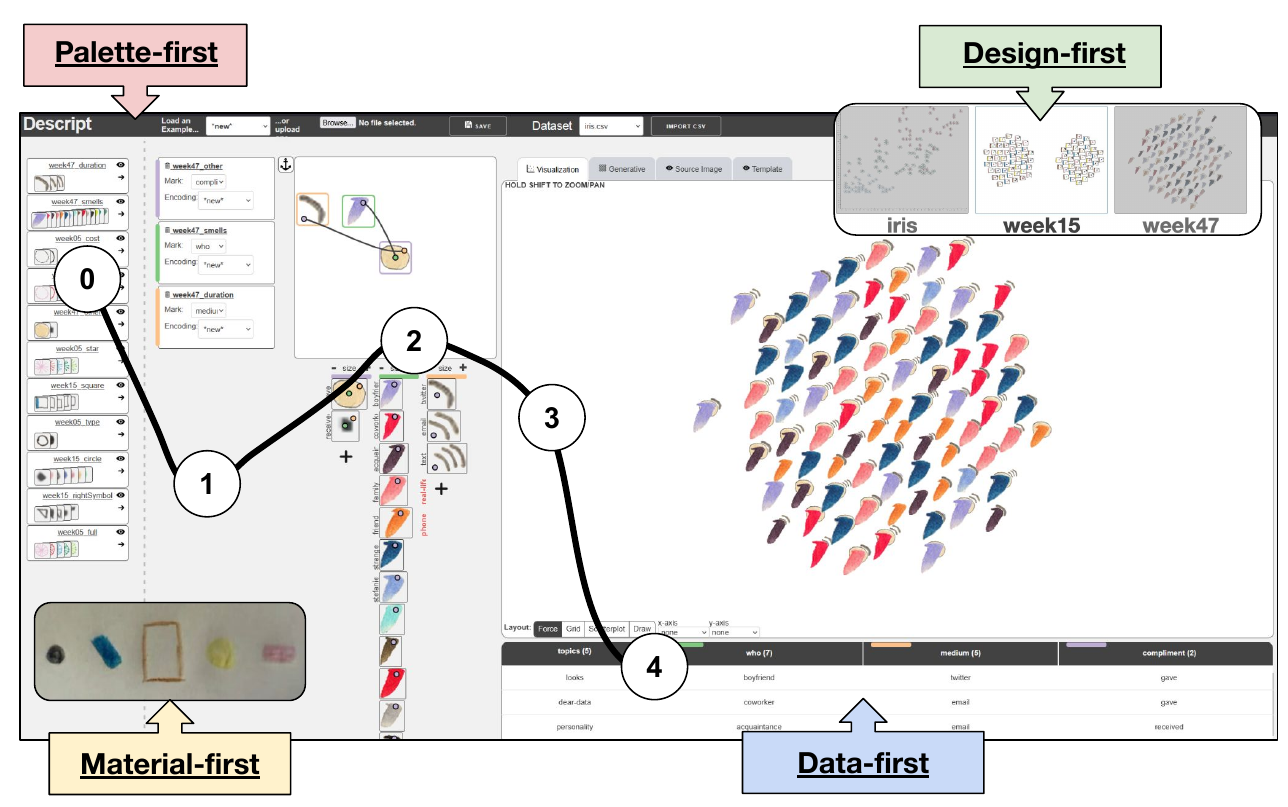}
    \caption{End-to-end \tool\ workflows: hand-crafted material is uploaded or loaded from a library; \ding{172} users extract or select palettes of marks extracted from the source image; \ding{173} palettes are then selected and bound to columns from a loaded dataset; \ding{174} palettes are then composed into glyphs by adjusting anchors and transformations; \ding{175} design exploration is achieved through alternative mappings, layouts, and visual refinements. \tool\ allows several entry points for different authoring paths: \workflowchip{workflowMaterial} {\em Material-first}, \workflowchip{workflowPalette} {\em Palette-first}, \workflowchip{workflowDesign} {\em Design-first}, and \workflowchip{workflowData} {\em Data-first} are available as entry points, all with a series of actions, such as exploration and iterative refinement.}
    \Description[The authoring interface with four entry points and an end-to-end workflow]{The Descript authoring interface is displayed as a background with a left to right arrow connecting the various entry point of the interface. Each entry point is emphasized with a callout sign.}
    \label{fig:workflow}
\end{figure*}

Building on the related work and our initial motivation to reuse hand-crafted material, we aim to make raster images a central authoring element for creating reusable marks that preserve complex shapes, textures, and composite visual structures. Four goals guide the design of \tool:

\begin{enumerate}[noitemsep,label=\textbf{G\arabic*},align=left]

    \item \label{T:material}\textbf{Support for any image-based visual material --} Authors should be able to extract marks from images of drawings, paintings, and illustrations, organize them into palettes, and extend these collections with edited or newly created marks. In particular, original shapes should be preserved, along with their relationships with other elements.

    \item \label{T:preserve}\textbf{Capture complex marks and their compositions while retaining their visual character --} Authors should be able to capture and combine marks with different shapes, textures, and irregularities that are key to preserving their visual styles~\cite{lupi_dear_2016, viegas_artistic_2007}. Composition should support both shared spatial relationships and adjustments to individual marks, allowing authors to inspect how their choices affect different combinations. This combination reflects the nature of hand-crafted material while supporting the hierarchical structure of abstract glyphs~\cite{ward_taxonomy_2002}.

    \item \textbf{\label{T:authoring}Preserve data association throughout authoring --} Support lazy data binding for categorical and quantitative attributes so marks remain linked to data as datasets and designs change. This preserves data mapping across edits and avoids the repeated manual updates required in free-form illustration tools~\cite{liu_data_2018}.
       
    \item \textbf{\label{T:reuse}Lowering friction in reuse --} Users should be able to sample, edit, and reuse visual material, palettes, and glyph compositions with minimal repetitive effort. When reuse requires further adaptation (\eg adding missing marks or correcting images), drawing and editing should be integrated into the same workflow.

\end{enumerate}

The \tool\ authoring environment was developed iteratively, with milestones tested with six lab colleagues who had no prior knowledge of the prototype and did not participate in the subsequent formative study. Mockups, previous versions, and their feedback are provided as supplementary material\footnote{\galleryurl}. The tool is available online (\toolurl).

\subsection{Image Palettes and Glyphs Abstraction}

Guided by these design goals, \tool\ organizes hand-crafted visual material into editable image-based marks, reusable palettes of alternatives, and glyph compositions. This approach relates to DataQuilt~\cite{zhang_dataquilt_2020} which connects extracted raster elements to data, and PiCCL~\cite{shi_piccl_2025} which supports parameterized pictorial composition and reuse. Building on these approaches, our contribution is to coordinate heterogeneous raster alternatives within a shared glyph design, with separately editable mark appearances, data associations, and anchor relationships. Shared composition rules and adjustments to individual anchors support differences in shapes, their relative alignment while retaining each mark as a reusable component from its palette. An adjustment to one sampled mark then updates its occurrences across glyphs while other alternatives retain their individual attachment settings.

This representation complements the workflow we present next, by preserving editable structures across authoring operations. This has been shown essential for creative authoring, such as demonstrated by StructGraphics~\cite{tsandilas_structgraphics_2021} to support constructing graphical structures before data binding, and MSC~\cite{liu_manipulable_2025} to separate scene components from operations that manipulate them. In \tool, authors can therefore curate palettes before choosing data, compose glyphs before binding attributes, or refine marks within an existing composition. Changing a binding preserves the composition and its anchors, although authors must establish appropriate associations with the new data. The workflow describes how authors proceed, the abstraction specifies which marks, alternatives, and relationships remain editable as their decisions evolve.

\subsection{Workflow and Authoring Paths}

We present the main workflow illustrated in Fig.~\ref{fig:workflow} using \tool. This workflow is motivated by (1) the nature of images, which require specific editing because each image is unique, and (2) the creative nature of the task. Thus, authors using \tool\ may begin from one or more source images (holding the creative visuals), then sample coherent marks, and organize them into palettes, before deciding which dataset or chart form they will support. We now detail the various authoring paths, which correspond to different starting points commonly found in authoring tools~\cite{satyanarayan_critical_2020}. 

\workflowchip{workflowMaterial}\textbf{\em Material-first workflow.} This authoring path enables users to inspect and better capture the craft qualities of the material~\ref{T:material}, using pan and zoom to inspect details that are often small and subtle. Users can then \textbf{extract marks} from it using one of three complementary selection methods: a rectangular selection, a free-form selection, or a semi-guided selection implementing the GrabCut algorithm~\cite{rother__2004}, which automatically separates foreground content from its background. This helps ensure that the complexity of the shapes is preserved \ref{T:preserve}. Extracted marks are then added to a \textbf{palette list}, to group and organize them in a coherent way for later reuse~\ref{T:reuse}. Back-and-forth operations are available to correct and customize marks before use, for instance, by converting them to grayscale, applying color-based filtering, refining them with a pencil tool, or removing residual background and artifacts with an eraser tool, through an editing interface (Fig.~\ref{fig:edit}) before saving them as a palette. Alternative marks can also be added when needed, \eg to fill gaps in a palette.

\workflowchip{workflowPalette}\textbf{\em Palette-first workflow.} Users begin with previously extracted palettes, following a reuse-first approach~\ref{T:reuse}. Because each palette has its own visual signature, size, and complementarity, users can browse and select palettes from the \textbf{palette collection}. This enables users to select a set of working palettes, preview their spatial organization, and compose them into glyphs using \textbf{anchor points}. Through lazy data binding, a palette is associated with a different column of a dataset, and a preview panel enables users to adjust or recompose the glyph as existing anchors, transformations, and composition structure are preserved and simply re-evaluated against a new binding. Palettes can be exported and edited with external tools if needed.

\workflowchip{workflowData} \textbf{\em Data-first workflow.} Users begin with a \textbf{dataset}, then progressively assign columns to palettes by drag and drop, similar to the shelf interaction in standard tools such as Tableau~\cite{tableau_business_2025} to achieve \textbf{data binding}~\ref{T:authoring}. \tool\ displays the association between each value of the chosen data column and its assigned image-based mark with empty placeholders if no palette or mark is available (Fig.~\ref{fig:teaser}~\ding{173}). This approach is well suited to categorical data, and discretization is achieved for continuous ones.

\begin{figure}[t!]
    \centering
    \includegraphics[width=0.6\linewidth]{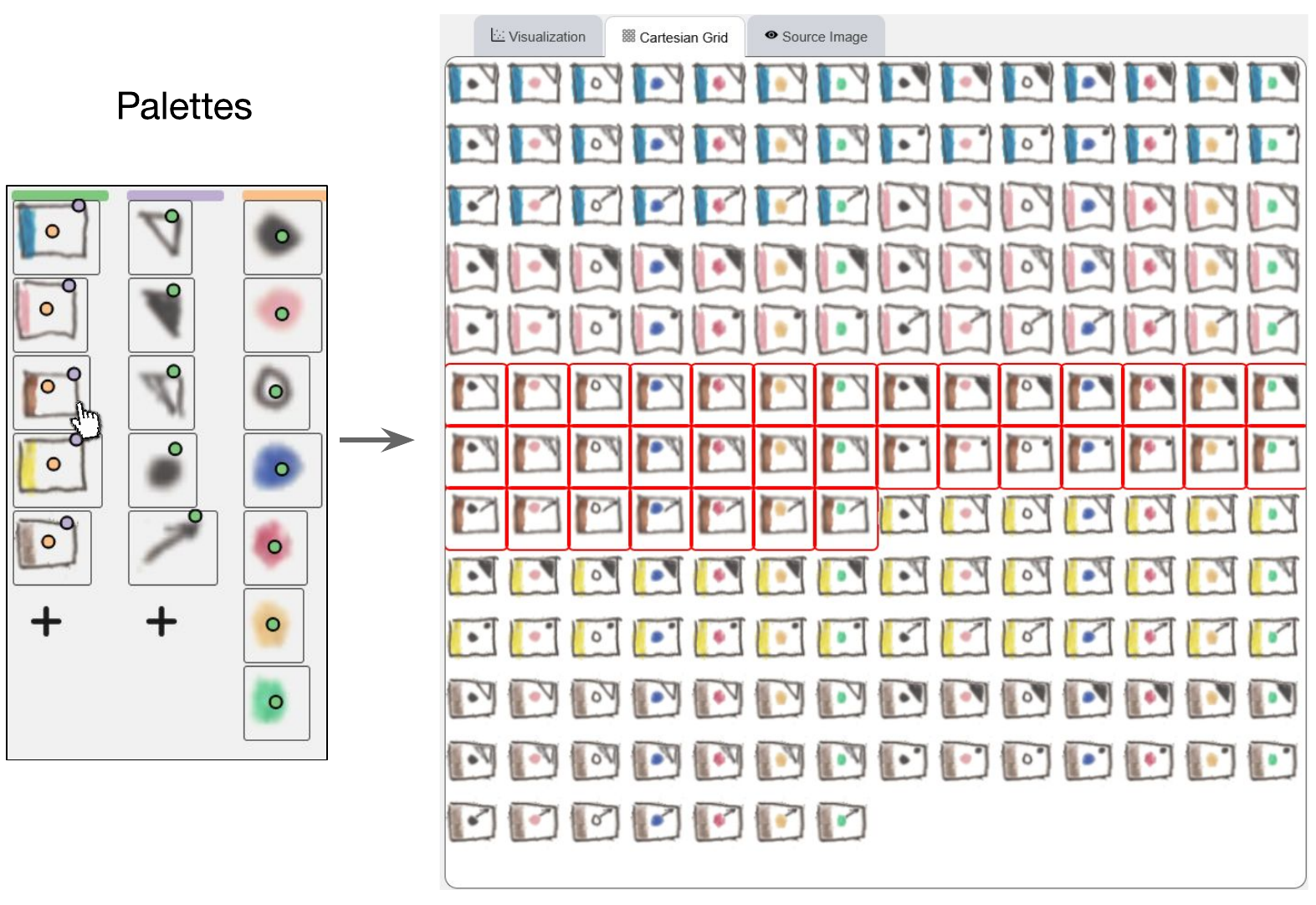}
    \caption{Generative design showcasing every combination of image-based marks, as glyphs, among two palettes sampled from Dear Data week 15. Such a view is particularly useful for quickly assessing which combinations of image-based marks may require further attention, which are highlighted on mouseover. For example, the circle anchor of the selected square might need specific adjustments.}
    \Description[Previewing combinations of marks and their anchors]{Palettes with squares of various colors, as well as rectangles and generate various combinations of glyphs with different anchor positions.}
    \label{fig:cartesian}
\end{figure}

\workflowchip{workflowDesign} \textbf{\em Design-first workflow.} A \textbf{layout rendering} panel displays the selected palettes and glyphs in various ways to dynamically assess the influence of design decisions. Such a rendering can take the form of a grid displaying every combination of selected palettes as a glyph, a view we refer to as the \textbf{generative panel} (as shown in Fig.~\ref{fig:cartesian}). In such a panel, which can be toggled by clicking on its corresponding tab, we compute the Cartesian product of the selected palettes, but alternatives such as the morph algorithm~\cite{brehmer_generative_2022} could be envisaged. This way, while browsing through the panel, users can assess whether, for example, an anchoring decision fits all image-based marks of a palette, which may vary in size and shape, or instead requires individual adjustments. A standard data-bound visualization can be used either as a preview of a glyph representation intended for a more traditional toolkit or as a final outcome, using force-directed, grid, scatterplot, or vertical and horizontal stacking layouts. Users can pan and zoom freely across the visualization. Users can further \textbf{customize layouts} and reorient individual marks/glyphs manually by dragging them, allowing for custom, ad hoc placement in a manner similar to DataQuilt~\cite{zhang_dataquilt_2020} and for drawing trajectories as in DataGarden~\cite{offenwanger_datagarden_2025}.

Other authoring paths are permitted by \tool\ and will be further investigated in the user study and discussion section. For instance, following~\ref{T:reuse}, users can freely revisit earlier steps at any point, sampling an additional image-based mark for a palette mid-composition, curating an image-based mark after it has already been bound to data, or re-binding a column after adjusting anchors, with all affected views updating in real time to reflect the change.

\section{Implementation Details}

\tool\ is a web application (\toolurl) that relies on several existing modules for specific workflow operations, including the OpenCV.js~\cite{opencv_opencv_2025} library for computer vision operations such as GrabCut~\cite{rother__2004}, background removal, and coloring, and D3~\cite{bostock_d3_2011} for rendering images, SVG visualizations, and interactions. Throughout \tool, until final rendering, image-based marks are manipulated as HTML canvas elements for faster computation.

Palettes and glyphs are represented as declarative JSON structures, which can be stored locally or on a dedicated server for persistent reuse across sessions (accessible in the palette panel (Figure~\ref{fig:teaser})). Image sources are preserved as URLs, while palette images are embedded as Base64-encoded strings, making exported palettes self-contained. Glyphs use relative anchor coordinates, allowing spatial relationships between marks to remain stable when marks are resized or rotated. Glyphs are regenerated only when their underlying composition changes, so positional updates and layout changes require little computation.

The JSON representation was designed with the intent to facilitate external rendering with code-based toolkits such as D3. To this end, we released a standalone open-source implementation for generating glyphs from palettes following our JSON structure (accessible here \codeurl). While D3 is currently the only supported external toolkit, we expect our representation to serve as a pivot format for other data-driven toolkits in future work.

\section{Formative Study}
\label{sec:user-studies}

We conducted a formative study of \tool, following practices established for evaluating creative visualization authoring tools~\cite{ren_reflecting_2018}. The study pursued two goals: to assess whether participants could complete an end-to-end authoring workflow, from extracting marks to reusing them in authoring a data visualization, and to investigate how designers might appropriate the proposed representation and workflow to produce creative visualizations. These two goals are addressed through two distinct activities, \textbf{T1} (and its follow-up, \textbf{T1bis}) and \textbf{T2}.

\textbf{Participants.} We recruited \nbParticipants\ participants from our network, each based in a different city, with a background in design and professional experience ranging from $3$ to $28$ years, and no prior involvement in the development of \tool\ (Table~\ref{tab:participants}). Among them, \textbf{P1} and \textbf{P3} were already familiar with compositions from the \emph{Dear Data} corpus before our interviews, \textbf{P2} designs data visualizations weekly, and \textbf{P4} and \textbf{P5} had occasionally produced data visualizations over the course of their professional careers.

\begin{table}[ht]
\centering
\caption{Participants' experience in design and data visualization and demographic information (top), along with their time allocation across tasks during the study (bottom).}
\Description{Table summarizing five study participants, P1 through P5, 
across two sections. Top section (demographics and experience): P1 is 
male, age 48, with about 28 years of design experience, and was familiar 
with the Dear Data project. P2 is male, age 34, with 5 years of design 
experience, not familiar with Dear Data. P3 is female, age 28, with 5 
years of design experience, and was familiar with Dear Data. P4 is 
female, age 33, with 12 years of design experience, not familiar with 
Dear Data. P5 is female, age 34, with 3 years of design experience, not 
familiar with Dear Data. Bottom section (time spent per task, in 
minutes): for task T1, times were 6, 7, 6, 9, and 13 minutes for P1 
through P5 respectively. For task T1bis, times were 7, 10, 18, 13, and 
22 minutes. For task T2, times were 22, 46, 26, 28, and 54 minutes.}
\label{tab:participants}

\begin{tabular}{lccccc}
& \textbf{P1} & \textbf{P2} & \textbf{P3} & \textbf{P4} & \textbf{P5} \\
\midrule
Age & 48 & 34 & 28 & 33 & 34 \\
Gender &   M & M & F & F & F \\
Design Exp. (years) & ~28& 5& 5& 12& 3 \\
Knew Dear Data & X & - & X& -& - \\
\midrule
T1 (min) & 6 & 7 & 6 & 9 & 13 \\
T1bis (min) & 7 & 10 & 18 & 13 & 22 \\
T2 (min) & 22 & 46 & 26 & 28 & 54 \\
\end{tabular}
\end{table}

\textbf{Apparatus.} Each study session took place remotely and lasted on average 1 hour 20 minutes (min 1 hour, max 1 hour 50 minutes), following a fixed script provided as supplementary material\footnote{\evaluationurl}. After introducing the study, obtaining informed consent, and collecting participants' background information, we conducted a 10-minute tutorial presenting \tool's interface and the end-to-end workflow by sampling image-based hand-crafted material. We informed participants that these operations could be performed in different orders (as illustrated in Figure~\ref{fig:workflow}). Then, participants completed the two tasks (\textbf{T1}, \textbf{T2}) using their own setup, and were encouraged to think aloud and share their observations. They were free to stop and ask questions at any time. Throughout both tasks, we recorded their screens and audio for the subsequent analysis reported in the following sections. Afterwards, participants were invited to provide feedback on their experience using \tool, share any frustrations they encountered, and discuss with us how the current version of \tool\ could be improved. The results, reported below, combine these discussions with our observations distilled from the session transcripts.

\subsection*{T1: Appropriating \tool}
\label{sec:T1}
The first task was designed to study whether participants could complete an end-to-end authoring workflow and subsequently adapt an existing design using \tool, providing an initial indication of whether participants could appropriate the core workflow.

\subsection*{Tasks and Method}
\begin{figure*}[t]
    \centering
    \vspace{-1cm}
    \includegraphics[width=.75\linewidth]{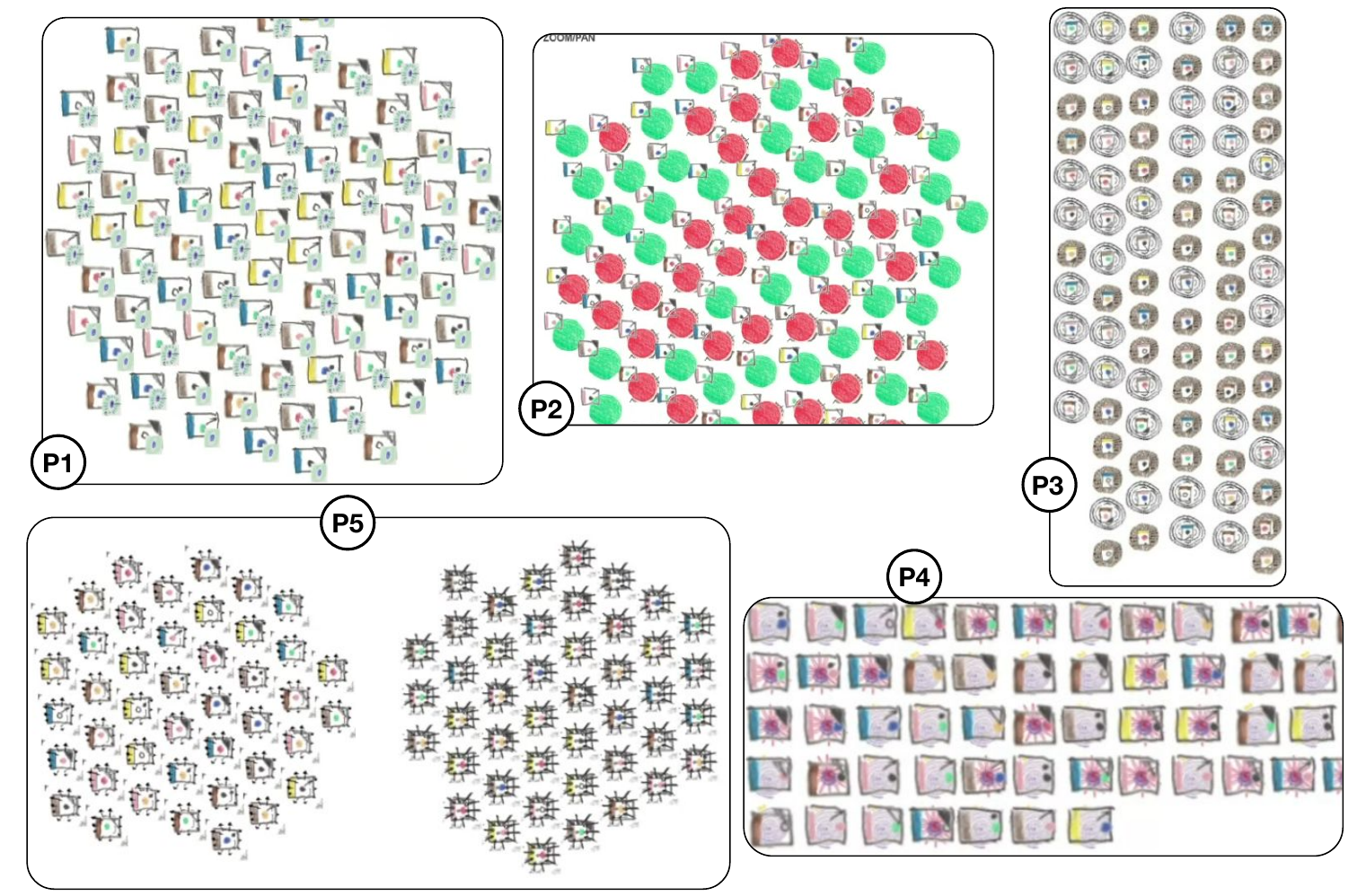}
    \caption{Gallery of visual alternatives for Dear Data \emph{Week 15 ``A Week of Compliments''} for the \emph{``compliments''} data column, made by the participants during task \textbf{T1bis}. We can observe three different strategies: adding a new visual in a corner (\textbf{P1}, \textbf{P2}), surrounding the previous design (\textbf{P3}, \textbf{P5}), and adding a background (\textbf{P4}).}
    \Description[Five participants contribution to an existing glyph composition]{P1 attaches a small colored mark near the lower-right corner of each square. P2 adds a larger red or green circle below and to the right. P3 surrounds the squares with concentric circular lines or shaded circles and arranges them in columns. P4 places pale circular or radiating marks behind the existing components in a grid. P5 surrounds the squares with inward- or outward-pointing strokes and separates the resulting glyphs into two clusters.}
    \Description[Photographs of participants' hand-drawn source material]{Six photographs show marks drawn on paper. P2 contributes an irregular closed outline on squared paper. P3 draws radiating strokes around a square opening and concentric circular lines, also on squared paper. One photograph from P5 shows two square glyphs labeled receive and gave. Three further photographs from P5 show groups of colored symbols, geometric shapes, and communication symbols, including a heart and a question mark. Paper grid lines, differences in illumination, and the textures of pen and colored-pencil strokes remain visible.}
    \label{fig:t1bis}
    
\end{figure*}

Participants were asked to reproduce a target visualization inspired by Week 15, \emph{A Week of Compliments}, from the \emph{Dear Data} project~\cite{lupi_dear_2016}. As a first step, all graphical elements required for this task were already extracted and organized into palettes, supporting a \textbf{\em Palette-first} authoring path. This amounted to a total of three available palettes, which participants had to select, combine into a glyph, bind to data, and arrange in a custom layout (Fig.~\ref{fig:t1bis}).

A dataset was also provided and pre-loaded, following the same structure as the original but populated with different data. It contains four categorical dimensions: \emph{Topics}, with five values represented by colored squares; \emph{Who}, with seven values represented by colored circles placed within the squares; \emph{Support (Medium)}, with five values represented by symbols positioned in the upper-right corner; and \emph{Compliments}, with two values separating compliments given and received into left and right groups.

Once participants felt confident that they had reached their target visualization, they were introduced to a follow-up task, referred to as \textbf{T1bis}, which consisted of exploring design variations by adding a new palette of their own making to represent the \emph{Compliments} column of the dataset. For this task, participants were invited to sample their own graphical elements, either from the \emph{Dear Data} collection or from a picture of drawings they made during the interview.

\subsection*{Results} All participants were able to complete the task \textbf{T1} with no or minimal guidance, in 6--13 minutes (mean = 8 minutes). Because the task relied on a supplied dataset, pre-extracted palettes, and a preceding tutorial, this timing should not be read as a general measure of authoring efficiency. Instead, it indicates that participants were able to grasp the core palette-selection, glyph-composition, data-binding, and layout operations within the scope of this constrained task. Task \textbf{T1bis} varied more substantially in duration, depending on whether participants chose to draw their own material (slowest, \eg \textbf{P5}) or sample marks from existing images (\eg \textbf{P1}). In what follows, we report our observations and the main insights emerging from discussions with participants.

\textbf{Different workflows --} We noticed that, even within such a guided task, participants followed different interaction patterns in pursuit of different intermediate goals. In particular, they differed in when they chose to add palettes to the composition.
Regardless of path, all participants moved back and forth between the preview and composition views to adjust palette anchors and find settings that best fit all marks. Participants \textbf{P5}, \textbf{P2}, and \textbf{P1} first dragged all desired palettes into the composition, bound them to data, and then adjusted their anchors. Others (\textbf{P3}, \textbf{P4}) completed each palette individually before adding the next.

\textbf{Flexibility and learning curve --}  While \tool's flexibility supported a range of authoring strategies, it also came at the cost of a steeper learning curve. Some participants (\eg \textbf{P5}) were unsure about where to start and felt overwhelmed by the number of operations available at once. \textbf{P2} said they would have preferred \emph{``a narrower scope at first, and then have details hidden in panels''}. \textbf{P5} described the available possibilities as \emph{``too much creativity for me, I need to be more guided''}. By contrast, \textbf{P1} and \textbf{P3}, who were already familiar with \emph{Dear Data} visualizations, were the fastest to complete \textbf{T1} and showed no hesitation, suggesting that prior familiarity with the target design helped offset this initial onboarding cost. 

At the same time, participants became increasingly confident as they interacted with the system. After completing both \textbf{T1} and \textbf{T1bis}, nearly all participants expressed feeling more confident. For example, \textbf{P3} said \emph{``I thought it would be harder''}, while \textbf{P2} said that it was \emph{``simpler than it looks''}, \textbf{P4} mentioned that \emph{``I was confused at first, but now I understand''}, and finally \textbf{P1} said that \emph{``now I understand how it works technically''}. Together, these observations suggest a tension between exposing a broad creative space with multiple authoring paths and providing sufficient onboarding. Future iterations could therefore progressively reveal authoring operations while retaining the ability to move freely between them once users understand the underlying representation.

\textbf{Preview and experimentation --} Upon completing \textbf{T1}, many participants began exploring what \tool\ could offer through freer interactions, such as trying transformation encodings, adding new palettes from the available collection, swapping layouts, and changing anchor links to form new connections. During this exploration, \textbf{P3} commented that \emph{``the preview is useful''}, and \textbf{P2} added, \emph{``I like that it updates automatically when I do modifications''}. Lastly, \textbf{P1} expressed that \tool\ \emph{``automates a lot of things that would be laborious otherwise''}, thus \emph{``giving [me] more time to explore''}. 

gallery of participants' creations made during task \textbf{T1bis}, \ie changing the representation of compliments in \emph{Dear Data}'s Week 15 original design by sampling new images. During this task, participants \textbf{P5} and \textbf{P3} found it more suitable to draw their own marks on paper, photograph them, and upload the result to \tool. In both cases, their additions focused on surrounding the initial glyph. These examples illustrate how authors could introduce personally authored raster material into an existing design and associate it with data, supporting the goal of preserving data associations as designs evolve (\ref{T:authoring}). As explained by \textbf{P1} and \textbf{P4}, the \emph{``new palette must be simple to avoid overcrowding the composition''}. Participants \textbf{P2} and \textbf{P4} introduced this new palette as a background of the original glyph, and hence had to find colors that did not overshadow those from other palettes. Finally, participant \textbf{P1} added a new mark at the bottom right corner of each square.

\subsection*{T2: Open-ended Authoring}

The second activity examined how participants used \tool\ when no target visualization or authoring path was imposed. Participants instead worked with source images and datasets of their choice, or with examples already available in \tool.

\subsection*{Tasks and Method}

Participants were free to begin from source material, an existing palette, a dataset, or an existing design, and to revisit earlier decisions throughout authoring. During this task, participants were encouraged to test the limits of \tool. This activity allowed us to observe how the different authoring paths supported personal expression, reuse of visual material, and open-ended design exploration. To this end, \tool\ was pre-loaded with a set of popular datasets (\eg \emph{Iris}, \emph{Titanic}, \emph{Tips}, and \emph{Penguins}), along with our version of \emph{Week 15} (used in \textbf{T1}) and \emph{Week 26} of \emph{Dear Data}. Additionally, the collection of available palettes was expanded beyond \textbf{T1} to include visual representations from \emph{Week 05} and \emph{Week 47} of \emph{Dear Data}, chosen arbitrarily for their diversity. We collected the various materials participants produced to understand how they selected particular entry points and authoring paths. This task ended when participants deemed their creation satisfactory.

\subsection*{Results}
Participants completed the open-ended activity individually, taking 22-54 minutes (mean = 35 minutes). All participants except \textbf{P3} used the same dataset as in \textbf{T1}, as they felt more comfortable with it and judged it more suitable for this task. \textbf{P1}, for instance, argued that such a dataset~\emph{``felt more personal''}. Upon completing their design, \textbf{P4} also explored how it would translate to other datasets. \textbf{P3}, by contrast, chose to represent the \emph{Titanic} dataset, commonly used in machine learning education, which includes around $900$ rows. Participants' creations, along with design alternatives, can be observed in Figure~\ref{fig:teaser}, with \textbf{P1} authoring~\ding{172}, \textbf{P2}~\ding{173}, \textbf{P3}~\ding{174}, \textbf{P4}~\ding{175} and~\ding{176}, and finally, \textbf{P5} designing~\ding{177}. In what follows, we report the feedback and insights provided by the participants and reflect on their authoring practices.

\textbf{Reusable material supports personal appropriation --} Starting from a blank canvas, with only a handful of pre-loaded palettes, and no target design, led participants to ground their design choices in personal associations. This was especially visible in how participants chose to represent the \emph{Compliments} dimension: \textbf{P1} explained that \emph{``to me a compliment is a round shape''}. \textbf{P5}, by contrast, chose to \emph{``convey confusion''} directly through the mark itself, \emph{``because I'm not good with compliments''}, hence turning a moment of personal hesitation about the topic into part of the visual encoding, rather than a barrier to completing it. \textbf{P4}, meanwhile, chose to \emph{``make a heart''} layout, illustrating how the same data value could be encoded through entirely different, personally meaningful marks. While doing so, \textbf{P4} also manually edited each sampled mark from \emph{Week 05}, because \emph{``I want them to have tiny feet''}. \textbf{P5} similarly leveraged personal associations with drawing tools, choosing an ink pen to represent \emph{Work} \emph{``because it feels more corporate''}, while drawing marks for private-life attributes with colored pencils. \textbf{P5} also expressed a wish to \emph{``make sentences''}, and hence aligned the palettes of their glyphs horizontally, left to right in a grid layout.

Beyond individual marks, participants also reflected on the broader value of this level of customization: \textbf{P2} noted that \emph{``there is a lot of customization, this is really powerful''}, adding that they \emph{``could make better visualizations for their clients''} with this level of control. Together, these observations illustrate how \tool\ supported participants in expressing their own relationships to the data through visual encodings, and, in the process, designing visualizations meaningful to them.

\textbf{Designing with encodings --} Aside from building and using palettes, participants also explored how palettes could be transformed to represent data, a strategy both \textbf{P1} and \textbf{P3} chose for their designs. \textbf{P1} explained this choice by noting that building glyphs with \emph{``multi-dimensional data may result in cluttered designs''}. They accordingly explored opacity, size, and orientation encodings to represent a data dimension omitted from their current design; finding the default opacity and orientation mappings unclear, they fell back on size encoding instead. \textbf{P3} similarly leveraged encoding transformations to limit the number of palettes displayed, picking a color encoding on a black palette to represent Gender as a purple or green dot, and mark size to display Age, a linear dimension. While such an encoding may be limiting for in-depth analysis, it helped them identify broad trends, such as \emph{``most of the old males perished''}. While participants \textbf{P1}, \textbf{P4}, and \textbf{P2} found encoding transformations powerful and desirable, they also wanted more fine-grained control over which value each encoding represents, and over the parameters of the transformation itself (\eg selecting a decreasing scale for size).

\textbf{Handling larger datasets --} Both \textbf{P3} and \textbf{P4} explored the representation of the \emph{Titanic} dataset, which includes around $900$ rows and $12$ columns, a sharp contrast with \emph{Dear Data}, whose weekly datasets rarely exceed a hundred data points (as in the \emph{Week 15} example by Giorgia Lupi, or \emph{Week 26} by Stefanie Posavec~\cite{lupi_dear_2016}). Expressive marks are not free, as increasing the richness of an individual glyph increases both rendering cost and perceptual density, making the material particularly well suited to small, unit-based datasets, but less appropriate for large-scale visualization. \textbf{P3} and \textbf{P4} were accordingly driven toward simpler designs to preserve the readability of their charts. \textbf{P3}, for instance, stated \emph{``I will do something simple''}, reflected in their contribution to the gallery (Figure~\ref{fig:teaser}~\ding{176}), which was made from only $2$ palettes. Both participants were also hesitant about which layout would be most suitable, between a force-directed one and a grid ensuring even spacing. This larger number of glyphs also introduced a performance issue: re-generating glyphs after direct manipulations (\eg anchor adjustments) introduced a noticeable latency, on the order of one second, before the effect appeared in the preview.

\begin{figure}[t]
    \centering
    \includegraphics[width=.95\linewidth]{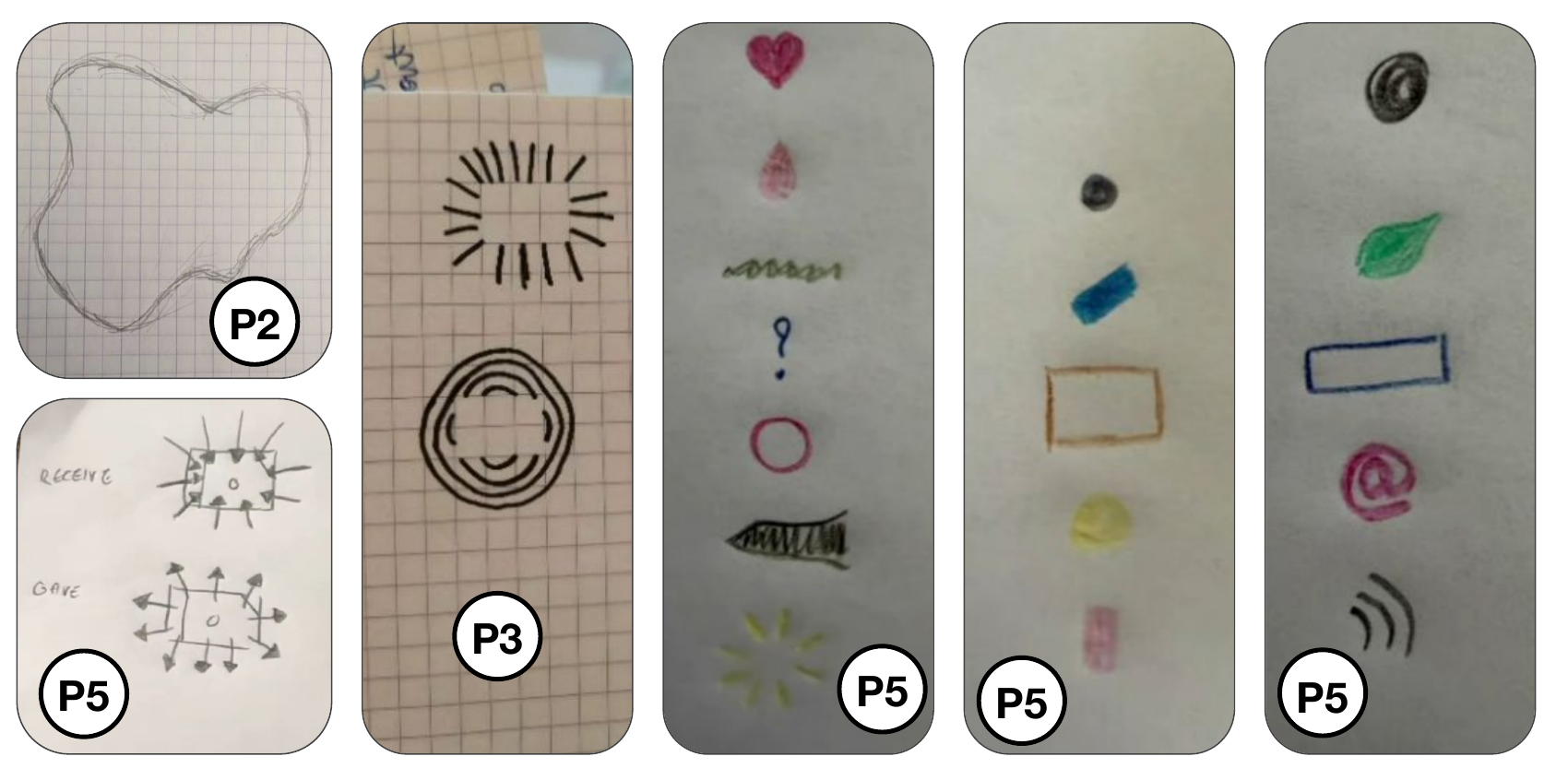}
    \caption{Gallery of hand-crafted materials drawn by participants \textbf{P2}, \textbf{P3}, and \textbf{P5} during the formative study. Ambient lighting at the time each photograph was taken altered the color of the source material, which can hinder the use of color-based encodings, as visible in \textbf{P5}'s contribution (right). Additionally, \textbf{P2} and \textbf{P3} drew on a checkered notebook, whose grid lines had to be removed during curation.}
    \Description[Composite of hand-drawn visual encodings created by participants]{Composite of hand-drawn visual material created by participants P2, P3, and P5. The drawings include irregular outlines, arrow-based diagrams, radial and concentric shapes, and collections of colored and black symbols such as hearts, droplets, rectangles, spirals, leaves, an at-sign, and sound waves. Some drawings are on graph paper. The figure also illustrates variation in apparent colors caused by ambient lighting.}
    \label{fig:handdrawn}
\end{figure}

\textbf{Drawing new palettes --} All participants drew their own materials (illustrated in Figure~\ref{fig:handdrawn}) or edited existing ones. Participants \textbf{P2}, \textbf{P3}, and \textbf{P5} relied on pen and paper to produce marks, then captured pictures of their creations to load into \tool. In doing so, they found that the ambient lighting at the time could affect the color of the resulting image. \textbf{P5}, for instance, said \emph{``the color correction is off on this one, I will draw over it''}, while \textbf{P2} expressed \emph{``in a real scenario I would have set up proper lighting''}. While we implemented a grayscale filter in the edit panel to address this issue, only \textbf{P5} and \textbf{P3} experimented with it on their marks without any color, and did not use it in their final creations. Participants also commented on how our GrabCut implementation could yield incomplete results that required further manual edits for background removal, making the whole process meticulous and time-consuming for detailed pieces. To address this, \textbf{P2} took a distinctive approach, combining hand-drawn palettes containing a single element with pictorial icons sampled from their own library, explaining that this let them \emph{``quickly visualize how it would look''} before taking the time to \emph{``draw properly''} the palettes they ultimately validated.

\textbf{P1} and \textbf{P4}, by contrast, relied on existing materials, which they opted to edit during their authoring path. \textbf{P1} did so not to build a new design, but rather because the contrast between palettes in their composition felt lacking and needed to be emphasized. \textbf{P4}, conversely, edited existing palettes to personalize them, in some cases using them as an overlay to draw over and change their colors, or using the color-sampling feature to customize their shape and add variability. Finally, \textbf{P5} took a more improvised approach, adding a placeholder palette with a number of marks matching their intent, then drawing a whole new palette digitally in the edit panel, since \tool\ does not currently support drawing digital marks directly, aside from sampling images from other systems. They explained this choice by noting that \emph{``it is faster to experiment that way''}.

\begin{figure}[t]
    \centering
    \includegraphics[width=.85\linewidth]{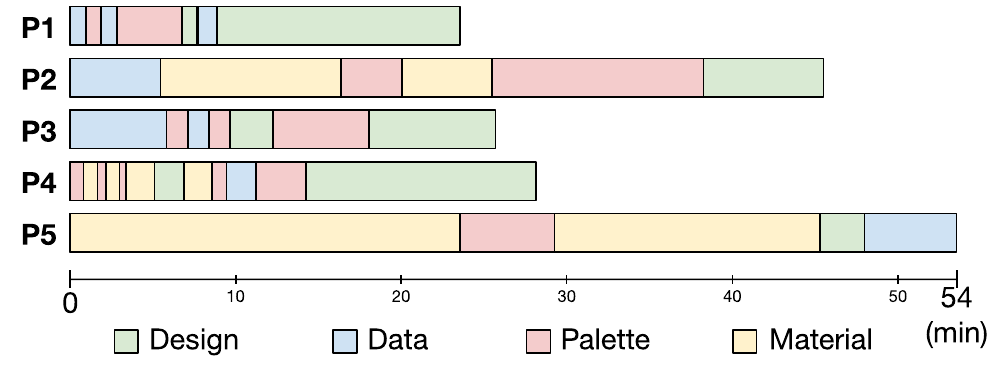}
    \caption{Time allocated by participants to different authoring steps, shown in chronological order, while completing task \textbf{T2}. This highlights different strategies, such as \textbf{P5} who focused on drawing materials first, whereas \textbf{P1} and \textbf{P4} configured their palettes faster, but spent more time settling on their designs.}
    \Description[Chronological authoring activities of the five participants]{Five horizontal bars show the sequence and duration of activities for P1 through P5 on a shared time axis from 0 to 54 minutes. Segments distinguish design in green, data in blue, palettes in pink, and material in yellow. P1 and P3 begin with data and revisit palette and data operations before finishing with design. P2 begins with data, alternates between material and palette activities, and ends with design. P4 makes frequent early transitions between palettes and material, later visits the data, and finishes with an extended design phase. P5 spends most of the session on material, interrupted by palette work, and ends with design followed by data operations.}
    \label{fig:T2Workflow}
\end{figure}

\textbf{Entry points and workflows.} Figure~\ref{fig:T2Workflow} depicts how participants divided their attention while completing task \textbf{T2}. \textbf{P1}, \textbf{P2}, and \textbf{P3} used the dataset as their entry point, browsing the available datasets and the data table. Among them, \textbf{P1} and \textbf{P3} followed the same pattern, \ie alternating between palettes and data before finally settling on which layout and space their glyphs should occupy. \textbf{P2} followed a different path, choosing instead to draw and gather visual material for each palette in turn before moving on to the next.

\textbf{P4}, by contrast, hesitated and looked for inspiration, using the available palettes as an entry point and repeatedly going back and forth between them and selecting whichever palettes best matched the visual material they found interesting. They explained that sampling new material themselves would \emph{``take too much time''}, preferring instead to first assemble a visualization they could \emph{``clean up later''}. This led them to experiment with several layouts before settling on a heart shape as the most suitable, and they judged their design satisfactory without ever returning to gather the material that had originally inspired them.

\textbf{P5} preferred working with personally meaningful marks. After brief reflection, they declared, \emph{``ok, I know what I want to do''} and began drawing their own material. They grouped marks into palettes while drawing and, despite creating most marks in one sitting, photographed each group separately so they could sample them into individual palettes. They then added each palette to the composition before moving on to the next, having already envisioned a particular layout, which they selected after curating their palettes, before finally binding them to the data.

This illustrates that \tool\ does not impose a single order of authoring operations, but instead supports participants through three distinct entry points: dataset, palettes, and raw material. This flexibility accommodated both exploratory and intention-driven approaches, with some participants discovering a design by alternating between data and visual material, while others began with a concrete idea and progressively realized it.

\section{Discussion and Limitations}

We discuss the expressiveness of \tool\ and its limits in handling creative material beyond hand-drawn sources, followed by the limitations of our evaluation, the current prototype, and the broader implications of reusing existing material and generative AI.

\subsection{Study Scope and Broader Applicability}

\textbf{Participant pool and ecological validity --} Our study has several limitations common to formative evaluations of creative authoring systems~\cite{ren_reflecting_2018}, as our participant pool is limited to \nbParticipants\ designers and is not demographically diverse. Our study conditions also offer only partial ecological validity: while conducted remotely in participants' own environments, the tasks themselves were prescribed rather than self-directed, relied on provided rather than personal datasets and material, and followed the study protocol rather than participants' own working rhythm and deadlines. The short duration of the study does not allow us to establish how these practices would evolve as designers repeatedly reuse, modify, and reorganize their material across multiple projects and datasets. A longitudinal study, in which participants use their own work environment, bring their own material and datasets, resume work across sessions, and move more freely between tools, would provide a more ecologically valid evaluation.

\textbf{Beyond the assigned tasks --} Several participants spontaneously projected \tool\ onto contexts beyond the tasks we asked them to complete. Two participants considered it as a teaching tool: \textbf{P1} and \textbf{P3} asked whether \tool\ could be used to teach data visualization design in their own classes, with \textbf{P1} noting that it \emph{``is a great way to learn [about] data representation beyond traditional shapes,''} while \textbf{P3} suggested it could \emph{``bolster creativity''} in their classes. \textbf{P2} instead saw a use case closer to their own daily work, imagining \tool\ as a way to produce \emph{``more readable reports''} from multi-dimensional datasets that \emph{``we represented as tables but were too hard for them to understand.''} This interest extended past the interview itself: both \textbf{P2} and \textbf{P4} asked if they could continue exploring \tool\ on their own, while \textbf{P3} expressed a desire to use it for personal side projects involving their own data, a spontaneous signal of interest beyond the study, though one that also underscores the provenance and data-handling considerations given that such use would involve participants' own personal material rather than study-provided datasets.

\subsection{Desired Features and UI Frictions}

\textbf{Chart types and layouts --} The current prototype supports only basic unit-based visualizations~\cite{park_atom_2018}, with a limited set of layouts (scatterplot, grid, and force-directed). It does not directly support temporal, space-filling, or geographical visualizations. While this limits the range of designs that can be authored and evaluated, our main goal was the construction and reuse of image-based marks and glyphs, rather than comprehensive graphical coverage. \tool's free-drawing and editing modes partially extend this range, and support for additional visualization types could be added in a future version, while \tool's export features already allow authored material to be incorporated into other charting or authoring environments.

\textbf{Composition and layering control --} Several participants (\textbf{P2}, \textbf{P3}, \textbf{P4}) wanted finer control over composition and layering, highlighting opportunities to further support \ref{T:preserve} through adjustments to individual marks, their spatial relationships, and glyphs as a whole. \textbf{P2}, for instance, wished to adjust the stacking order of palettes directly by dragging them in the composition panel, with palettes drawn on top receiving the lowest index, rather than relying only on the indirect ordering imposed by the anchoring hierarchy. This suggests that drawing order and spatial hierarchy, which \tool\ currently couples through anchors, may need to be exposed as separate controls. \textbf{P4} similarly wanted a brushing selection in the preview panel to more easily gather individual glyphs (\eg to arrange them into a given shape), a need also echoed by \textbf{P2} and \textbf{P1}, who wanted finer control over the spacing between glyphs while completing \textbf{T1}. Relatedly, participants wanted the option to apply encoding transformations at the level of an entire glyph rather than to each palette individually. \textbf{P1} explained that having only the ability to transform individual palettes did not match their intention to \emph{``modify the orientation of the whole glyph.''}

\textbf{Towards finished, shareable visualizations --} A further set of requests pointed toward using \tool\ beyond an exploratory design probe, as a system for producing finished, shareable visualizations. \textbf{P2} and \textbf{P4} wanted support for background images underlying a composition, echoing prior work that embeds pictorial marks onto contextual photographic backgrounds~\cite{coelho_infomages_2020}. Similarly, they, along with \textbf{P3}, wished \tool\ could be used to add titles, labels, and legends directly to the preview and export the result as an SVG for further manual refinement and integration with other material in their existing workflow, such as Figma~\cite{figma_inc_figma_2025}, rather than only as an intermediate artifact meant for a downstream, code-based toolkit.

\textbf{Interface friction --} Finally, participants also pointed to interface-level friction rather than missing capabilities. \textbf{P3} found the data table too distant from the palette-binding controls, noting that \emph{``these two panels are too related to be this far apart''} requiring repeated back-and-forth between two separate areas of the interface during data binding. \textbf{P5} similarly commented that the workflow could be made more fluid with a few interface refinements. Together, these observations suggest that beyond \tool's core authoring model, a next iteration would benefit from closer attention to composition controls, export fidelity, and interface layout.

\subsection{Marks and Responsible Sampling}

\textbf{Combining diverse image sources --} Because palettes are composed of raster images rather than vector shapes, binding them within a single glyph raises a technical challenge: images from different palettes must be reconciled despite potentially differing shape, size, or pixel resolution. \tool\ addresses this challenge by automatically scaling down any image-based mark larger than an arbitrary $80\times80$ pixel threshold, avoiding acute size disparities. Moreover, each palette's size and orientation can be adjusted manually to fit an intended design choice. For example, a user may want to display a palette smaller than its default size so that it fits within another, resulting in the glyphs depicted in Figure~\ref{fig:cartesian}. Similarly, the anchor points of each image-based mark can be adjusted manually by dragging them within the detail panel (Figure~\ref{fig:teaser}~\ding{174}), to compensate for differences in shape or imperfections between marks. 

This mechanism operates purely on pixel dimensions once marks have already been extracted, and is therefore agnostic to the visual origin of a mark. As such, nothing in \tool's authoring pipeline distinguishes an image sampled from a hand-drawn postcard from one sampled from a photograph. However, the use of photographs to design personalized glyphs in \tool\ remains untested, while resolving stylistic and semantic disparities between, \eg a photograph and a sketch, so that the resulting glyph reads as a coherent whole rather than a mismatched collage, remains an open question we leave to future work.

\textbf{Responsible use of existing material --} While \tool\ enables the reuse of existing material through its workflow and prototype, it does not grant permission to extract, modify, or redistribute that material; authors remain responsible for checking applicable copyright and license terms. When material is openly licensed, Creative Commons licenses~\cite{commons_sharing_2026} make permissions and requirements concerning attribution, adaptation, and commercial use explicit. Future versions of \tool\ should therefore attach provenance information to each source, mark, palette, and template. Similar to \emph{datasheets for datasets}~\cite{gebru_datasheets_2021}, such provenance could clearly credit authors and document the crafting process, \ie the material and tools used to create each element. These concerns are amplified by the rise of Generative AI~\cite{epstein_art_2023}, which we discuss in the next section.

\subsection{Opportunities for AI}

\tool\ currently uses neither generative AI to produce materials nor assistance in sampling, though the possibilities span the whole workflow. For instance, the sampling process could benefit from segmentation methods such as Segment Anything~\cite{kirillov_segment_2023} for background removal, as well as object-detection methods for faster extraction, while preserving the manual aspect of authoring by leaving selection and curation to the author. For drawing, controlled image-generation methods such as ControlNet~\cite{zhang_adding_2023} could support completing a palette by conditioning diffusion models on edges, segmentation maps, or user drawings, and could also help group marks into palettes by visual similarity. These possibilities could further support the material-first authoring path (\ref{T:material}) by helping authors extract and extend visual material while retaining control over its selection and curation. Yet, concerns regarding GenAI extend to creativity itself, as prior work in text writing has shown that, despite improving individual creativity, such tools may reduce collective diversity~\cite{doshi_generative_2024}.

Still, GenAI could lower the barrier to multimedia creation more broadly. LiveCanvas~\cite{shen_live_2026} treats visual layers as generative specifications, and provides an interface to specify intent (\ie text-based) and connect it to context (\ie time, location). For palette expansion and completion, GenAI could similarly help create variations and generate missing marks, though the responsible-use considerations discussed above apply equally here. A further promising direction is automating data binding, for instance by generating labels for marks and associating them with data attributes through direct matching by semantic similarity, or at a higher level, \eg using an image to convey a certain mood, confidence in the data, or general style.

\section{Conclusion}

This paper explored how reusable image-based palettes and their composition can broaden the visual vocabulary of data visualization and support flexible authoring practices. We introduced \tool, which demonstrates how hand-crafted visual material (\eg sketches, paintings, and illustrations) can become reusable components of data-driven visualization authoring. Guided by four design goals, we developed a workflow that samples raster regions into marks, gathers them into palettes, and composes palettes into data-bound glyphs from diverse entry points (\eg data-first or design-first). We report on a formative study with \nbParticipants\ designers that provides initial evidence of how designers may appropriate the workflow through different authoring paths and strategies. We also identify challenges in normalizing heterogeneous raster material, supporting a wider range of layouts and encodings, and reducing friction when transitioning between authoring tools and tangible materials. Careful attention to the ownership and provenance of visual material remains essential, in particular as new opportunities to support its creation and reuse emerge through generative AI.

\section*{Ethics and Privacy Statement}
Our study involved five adult participants who provided informed consent before participating. Screen and audio recordings were collected for research analysis and stored locally. We did not intentionally collect sensitive personal information beyond the background information necessary to characterize participants' design experience. Because \tool\ supports importing personal visual material and datasets, future deployments should provide clear controls for ownership, attribution, and privacy when such material is stored or shared.

\bibliographystyle{ACM-Reference-Format}
\bibliography{sync-references}

\end{document}